\documentclass[aps,pre,10pt,twocolumn,nofootinbib,tightenlines,superscriptaddress,amsmath,amssymb,final,letterpaper,floatfix]{revtex4-1}

\usepackage[utf8]{inputenc}
\usepackage{graphicx}
\graphicspath{{./}{../}}
\usepackage{amsmath,amssymb}
\usepackage{bm}
\usepackage{booktabs}
\usepackage[colorlinks=true,linkcolor=black,urlcolor=black,citecolor=black,anchorcolor=black,bookmarks=false]{hyperref}
\usepackage{xurl}
\DeclareMathOperator*{\argmin}{arg\,min}
\DeclareMathOperator*{\median}{median}
\newcommand{\cL}{\mathcal{L}}
\newcommand{\RMI}{\mathrm{RMI}}
\newcounter{suppsection}
\renewcommand{\thesuppsection}{\Alph{suppsection}}
\newcommand{\suppsection}[2]{\refstepcounter{suppsection}\subsection{Appendix \thesuppsection. #1}\label{#2}}
\newcounter{suppsub}[suppsection]
\renewcommand{\thesuppsub}{\thesuppsection.\arabic{suppsub}}
\newcommand{\suppsub}[2]{\refstepcounter{suppsub}\subsubsection{\thesuppsub. #1}\label{#2}}
\newcommand{\CompactTableSetup}{\scriptsize
\setlength{\tabcolsep}{8pt}\renewcommand{\arraystretch}{1.24}\setlength{\heavyrulewidth}{0.10em}\setlength{\lightrulewidth}{0.06em}\setlength{\cmidrulewidth}{0.06em}}

\begin{document}

\title{Nighttime light coactivation networks map coordinated urban growth worldwide}

\author{Baiyue He}
\affiliation{Institute of Data Science, University of Hong Kong, Hong Kong SAR, China}
\affiliation{School of Computing and Data Science, University of Hong Kong, Hong Kong SAR, China}

\author{Alec Kirkley}
\email{akirkley@hku.hk}
\affiliation{School of Computing and Data Science, University of Hong Kong, Hong Kong SAR, China}
\affiliation{Department of Urban Planning and Design, University of Hong Kong, Hong Kong SAR, China}
\affiliation{Urban Systems Institute, University of Hong Kong, Hong Kong SAR, China}

\begin{abstract}
Infrastructure planning and the monitoring of urban growth depend on knowing how development is coordinated among locations within a city. However, such coordination has been measurable only from commuting or transaction data, which are unavailable for most cities outside wealthy countries. Meanwhile, satellite nighttime light data are available for nearly all cities worldwide, but have been used to track the development of locations separately. Here we introduce coactivation networks, which link the locations of a city whose nighttime lights brighten anomalously at the same times, and whose links are selected nonparametrically to enable direct comparison across cities and time periods. We show that the locations linked in these coactivation networks serve more similar urban functions and have more coherent future development than matched unlinked locations across 650 cities worldwide. We also show that the degree distributions of these networks collapse onto a nearly universal form across world regions, city sizes and periods, and that the probability of a coactivation link decays along a common distance profile when separation is scaled by city size. Finally, we find that coactivation links recur in later periods substantially more often than expected based on their distance. Our results demonstrate that satellite data alone can reveal how urban growth is coordinated within cities worldwide, including in developing countries that lack commuting, transaction, and other spatial interaction data.
\end{abstract}

\maketitle

\label{sec:intro}
A city functions as a system of interdependent places, and quantitative models of cities link each location to others through commuting, trade, and local spillovers~\cite{redding2023quantitative,duranton2004}. Such spillovers are highly localized, with housing externalities vanishing on the order of 1~km~\cite{rossihansberg2010} and production externalities fading within around 10 minutes of travel~\cite{ahlfeldt2015}. Additionally, how strongly employment in a place responds to a local shock depends on the openness of the place to commuting~\cite{monte2018commuting}. However, identifying these spatial dependencies among locations requires bilateral data on commuting or transactions, and such data exist mainly for cities in wealthy countries~\cite{bryan2020cities}. Therefore, global analyses of spatial interactions in metropolitan areas must rely on modeled commuting flows when observed flows are lacking~\cite{morenomonroy2021metropolitan}.

Satellite observations, in contrast, cover nearly every city on Earth at regular intervals, and inventories of built land derived from these observations are used to map urban extent and expansion~\cite{gong2020annual}. Of these satellite measurements, nighttime light radiance is among the most consistent global measurements of human activity~\cite{roman2018blackmarble} and has been used in previous studies to estimate economic output and growth~\cite{henderson2012}. Daily and monthly radiance across regions has also been used to track extreme events such as the restoration of electricity in Puerto Rico after Hurricane Maria~\cite{roman2019puertorico}, and radiance within cities has been used to study the decentralization of urban growth resulting from public transport openings~\cite{gonzaleznavarro2018subways}. These analyses of nighttime lights treat the radiance of each sampled area as a separate time series, which allows for locating changes at each place but cannot show which places change together.

Comparing the timing of changes in nighttime light intensity across places can show which places are linked. Insights from spatial economics and population ecology show that once shocks common to a whole region are removed, simultaneous changes in two places point to a shared or transmitted shock, while changes at different times point to causes that are local in nature~\cite{liebhold2004spatial,bailey2016twostage}. In US metropolitan areas, for example, neighborhood housing booms began years apart, while housing busts began much closer together~\cite{ferreira2012neighborhood}. Shared timing also matters for infrastructure, because agencies cannot service all growth areas at once and must choose which areas to service together to avoid unused capacity~\cite{infrastructurensw2022strategy}. Importantly, in African cities, which grow as fragmented neighborhoods and need early and coordinated infrastructure investment~\cite{lall2017africa}, no existing measurement can indicate which places develop together.

This distinction between where change occurs and which places change together is long established in urban research, which separates the location of activity within a city from the dependence of places on one another. Studies of employment subcenters and polycentric form have been used to map the location of activity~\cite{giuliano1991}, while studies of functional polycentricity describe the interdependencies among activity centers~\cite{green2007functional}. However, because regions are often more polycentric in form than in function~\cite{burger2012}, the location of activity alone does not show how a city is organized. Flow data have also been used to show that the functional organization of a city need not be strictly hierarchical~\cite{roth2011}. Meanwhile, such dependencies among interacting places have also been shown to shape urban growth, since agglomeration spillovers attenuate within a few kilometers~\cite{rosenthal2020close}. Despite the role of interacting places in urban growth, few existing studies have followed neighborhoods through more than two points in time~\cite{delmelle2016trajectories}, which is too few to show which places grow together.

The dependence of places on one another is also used to define the city itself. Functional definitions delimit cities and regions by grouping areas that are strongly linked by human movement or communication~\cite{ratti2010redrawing,morelbalbi2024bayesian}, such that a city is itself a set of interacting places and its boundary follows from the relations between pairs of places. Comparisons of cities, such as those that identify regularities in how urban outputs scale with population and in human mobility \cite{bettencourt2007,gonzalez2008,schlapfer2021}, therefore require measures of the relations between places that are defined identically in every city, as the universality of such comparisons depends heavily on how cities are delimited~\cite{arcaute2015}.

In principle, commuting and mobility data could provide such measures, as they show interdependencies between places directly. However, the geographic coverage and regional delineations for commuting and mobility data differ across countries, which prevents consistent comparison across the global urban system. For African cities, for example, most of the data required for Sustainable Development Goal 11---which aims to make cities inclusive, safe, resilient and sustainable---do not exist~\cite{croese2021sdg11}. While mobile phone data have been used to locate the activity hotspots of cities~\cite{louail2014mobile} and to group areas whose phone presence changes together~\cite{trasarti2015discovering}, such data come from operators and are available for few cities. Nighttime light, in contrast, is globally available, but studies of nighttime light within cities have identified contiguous lit settlements~\cite{small2021nightlight} and located urban centers and subcenters from peaks in radiance~\cite{marull2023nightlight,ma2020polycentric}, which describes the structure of a city only at a single time. Time series methods for satellite imagery, meanwhile, detect and classify change at each pixel individually~\cite{verbesselt2010bfast,zhu2014ccdc}, and therefore do not relate the changes of different places. The dependence between places has also been measured from urban growth itself, but only as the average decline of growth correlations with distance across cities and regions~\cite{rozenfeld2008laws}, and such an average does not identify which places are correlated. Consequently, no existing measurement technique identifies the places within a city that change together in a form that is comparable across all cities worldwide and over time.

To fill this gap, we infer links between places from the timing of their changes in nighttime light, analogous to how the timing of regional activity is used to determine which brain regions work together in functional brain imaging~\cite{biswal1995functional,buckner2009hubs}. In the brain imaging case, a few moments of coincident high activity account for much of the correlation between regions~\cite{liu2013timevarying}, which indicates that coincident events contain most of the information about functional links. Shared timing has also been used to identify interactions in other systems, and in some of these systems co-occurrence anticipates later change. For example, influenza synchrony between US states follows commuting flows more closely than distance~\cite{viboud2006synchrony}, rising correlation among the units of an ecosystem precedes critical transitions~\cite{scheffer2009early}, and products that countries export together predict which products a country will export next~\cite{hidalgo2007product}. A related method, event synchronization~\cite{quianquiroga2002event}, links units when their unusual events coincide, as in climate networks that link grid points with synchronous extreme rainfall~\cite{boers2019complex}.

Here we introduce coactivation networks, which identify the places within a city that develop together from simultaneous changes in nighttime light intensity. Within this framework, each city is divided into grid cells and networks are constructed among these cells by first removing the mean seasonal change and citywide fluctuations, then linking the cells that repeatedly exhibit anomalous brightening during the same months. As the citywide component is removed before pairs are tested (an approach used in econometrics to separate common factors from connections between units~\cite{bailey2016twostage}), the inferred links describe dependence between individual pairs of locations beyond shocks that affect the whole city.

The number and location of links in the coactivation network for each city are selected, without tunable parameters, by a minimum description length criterion for reconstructing networks from pairwise dependence~\cite{malizia2026reconstructability,rissanen1978,newman2020improved}, such that the amount of structure that the data support (here, the number of links) is determined automatically by the data itself~\cite{peixoto2019reconstruction,kirkley2022regionalization,malizia2026reconstructability}. Networks can therefore be compared across cities with very different sizes and total amounts of nighttime light activity, which is more challenging with existing network inference methods that retain a fixed fraction of the strongest links or apply a significance filter at a chosen level~\cite{serrano2009backbone}. Our construction is nevertheless related to significance filtering, as our link score for binary event series is a function of the probability that Fisher's exact test assigns to the observed table of coincidences (Methods). The construction is thus also related to statistically validated networks~\cite{tumminello2011statistically} and to event coincidence analysis~\cite{donges2016event}. However, because the correction of the link score for the number of pairs in our case follows from the description length objective, the selection of links is entirely free of tunable parameters, which enables clear cross-city comparisons.

We construct coactivation networks for 650 cities across 126 countries over the period 2012 to 2025 and report three findings. First, locations that are linked in the coactivation networks serve more similar urban functions than unlinked locations that have similar amenities. Additionally, over the four years after the coactivation networks are measured, the development of linked locations in three building and land cover datasets is more coherent than the development of matched unlinked locations at the same distance. In the two datasets that are independent of nighttime light, this excess in coherence remains after matching on the prior development of each place, which indicates that coactivation networks are a leading indicator of joint development. Second, the degree distributions of the inferred coactivation networks collapse onto a nearly universal form across world regions, city sizes and periods. When separation is scaled by city size, the probability of a link also decays along a common profile across cities, and relative to this common profile the decay is steeper in Sub-Saharan Africa than in Europe and Northern America, indicating more localized coordination. Third, we show that the links between locations recur in nonoverlapping future time windows roughly three times more often than expected based on the distance between the locations, and recurrence is strongest relative to distance for the long links which lie beyond the range of local spillovers. Our findings establish nighttime light coactivation networks as a tool for examining the internal coordination of urban growth worldwide, particularly in the fast growing cities of Sub-Saharan Africa and South Asia where commuting and other spatial interaction data do not readily exist.

\section{Results}
\label{sec:results}

We measure nighttime light intensity with NASA Black Marble VNP46A3 Collection~2 monthly radiance data from January 2012 to December 2025, at a resolution of roughly 500~m~\cite{nasa_vnp46a3_002}. The cities in our study are taken from a published global catalog of urban nighttime light data with 653 entries~\cite{pei2025hdntl}, of which 650 have enough data for networks to be constructed (see Appendix~\ref{supp:spatial} and Supplementary Fig.~\ref{fig:supp-geography}). Each city is delimited by an administrative polygon from the Database of Global Administrative Areas (GADM)~\cite{gadm2022}, and we aggregate radiance data within hexagonal H3 cells~\cite{uber_h3} with areas of either 0.7, 5.2 or 36~km$^2$, the cell size chosen for each city using a network-independent rule (Methods). For each city we construct 11 networks from overlapping windows of 4 years, with consecutive windows starting 1 year apart.

\begin{figure*}[tbp]
\centering
\includegraphics[width=0.9\textwidth]{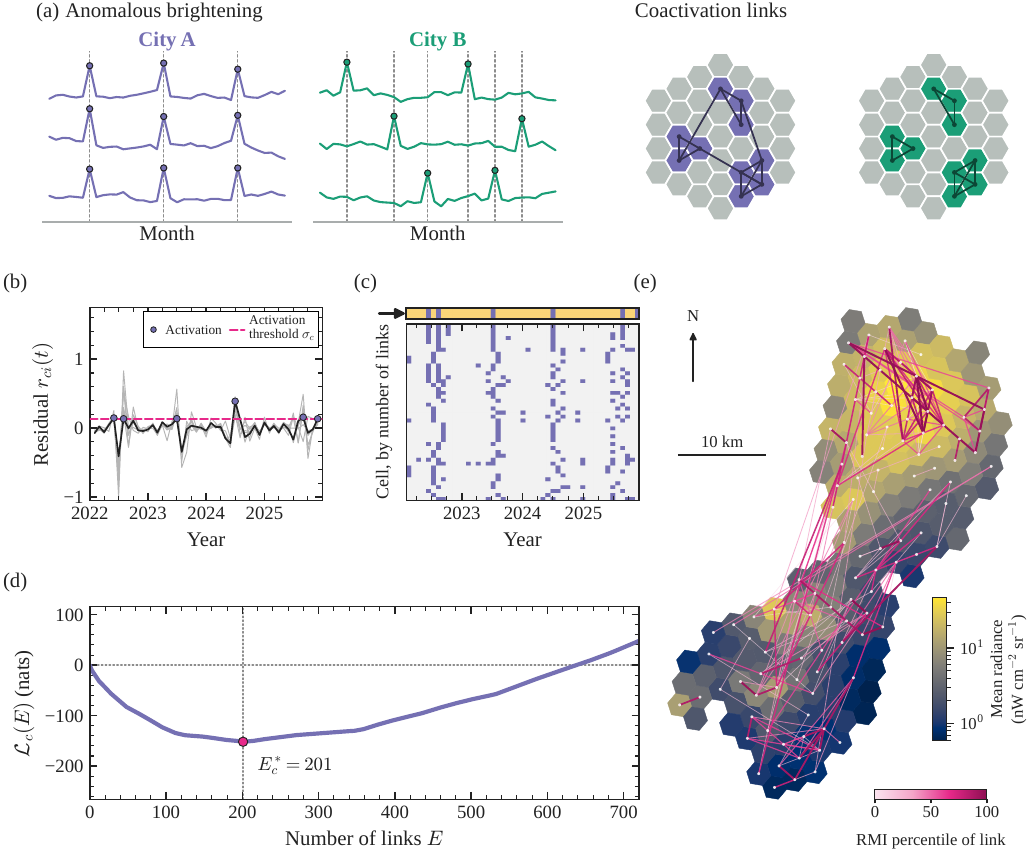}
\caption{\textbf{Construction of coactivation networks from anomalous brightening.} (a) Two illustrative cities whose built area grows by the same amount. In City A, districts brighten in the same months and are coordinated across the city. In City B, districts brighten at different times and form localized groups. (b) Residual monthly changes $r_{ci}(t)$ (Eq.~\ref{eq:residual}) for eight cells in Nagpur, India, from 2022 to 2025, together with the activation threshold $\sigma_c$ of the city (one standard deviation of the residuals across all cells in the city and time window). The intensity time series for the cell with the most links is drawn in black, with purple points marking its activations that cross the threshold. (c) Binary activation histories (Eq.~\ref{eq:activation}) of the 46 cells with the most links, ordered by number of links from the top. The arrow marks the cell highlighted in panel (b). (d) Description length $\cL_c(E)$ (Eq.~\ref{eq:code}) of the network with the $E$ highest-scoring links, relative to the empty network, for 177 cells and 15,576 possible pairs (only the first 720 links are shown for clearer visualization). The minimum selects 201 links and shortens the description length by 152 nats relative to a naive baseline in which no links are included to transmit the time series data. (e) Inferred coactivation network across the H3 grid cells, with the fill color of a cell indicating its mean radiance and the color of a link giving the percentile of the link's reduced mutual information (RMI, Eq.~\ref{eq:rmi}) within the network. Cells with at least one inferred link are marked by white points.}
\label{fig:framework}
\end{figure*}

Figure~\ref{fig:framework}(a) illustrates how two cities with equal growth in built area can differ in the coordination of this growth among their districts. City A's districts brighten during the same time periods and are coordinated across the city, while City B's districts brighten at different times and form localized groups that reflect local rather than long distance coordination. Figure~\ref{fig:framework}(b)-(e) show each step of the coactivation network construction process for the city of Nagpur, India. We first compute $\psi_{ci}(t)$, the monthly change in $\log(1+\text{radiance})$ of cell $i$ in city $c$. We then subtract the mean change of the same cell during the same calendar month, which removes the seasonal cycle, as well as the median over all cells at time $t$, which removes citywide brightening and dimming. These two subtractions leave a residual $r_{ci}(t)$ (Eq.~\ref{eq:residual} and Fig.~\ref{fig:framework}(b)), and we define a cell as active in month $t$ when its residual $r_{ci}(t)$ exceeds $\sigma_c$, the standard deviation of all residuals in the city and window (Fig.~\ref{fig:framework}(c)). Every quantity in these steps is computed from the data of the city itself, and the resulting activations are unchanged by any seasonal cycle of a cell's time series, any change that is shared by the whole city, or the overall size of the fluctuations across a city (Methods). For each pair of cells we count the months in which both cells, one cell, or neither cell is active, and from these counts we compute the reduced mutual information (RMI)~\cite{newman2020improved} of the pair, which is the information saved by coding the two activation histories jointly (Methods). Pairs are then added in order of RMI, and the minimum description length (MDL) criterion~\cite{malizia2026reconstructability} selects the number of links at which the information saved by the links most exceeds the cost of specifying them (Fig.~\ref{fig:framework}(d)). The cells and the selected links form the coactivation network of each city and window (Fig.~\ref{fig:framework}(e)), with the selection of the links not requiring any tunable parameters. Table~\ref{tab:definitions} lists the terms that we use to describe these networks and compare them with other data.

\begin{table*}[tbp]
\centering
\caption{Key terms that recur throughout the paper (each term is defined in full in Methods).}
\label{tab:definitions}
{\footnotesize
\renewcommand{\arraystretch}{1.7}
\setlength{\heavyrulewidth}{0.10em}\setlength{\lightrulewidth}{0.06em}
\begin{tabular}{@{}p{0.13\textwidth}p{0.07\textwidth}p{0.75\textwidth}@{}}
\toprule
Term & Symbol & Definition \\
\midrule
Activation & $a_{ci}(t)$ & A month in which the residual brightening of a cell exceeds the activation threshold $\sigma_c$ of its city. \\
Reach & $\lambda_c$ & The fraction of the cells of a city that are in its largest group (connected component). \\
City scale & $\widetilde d_c$ & The median separation of all pairs of cells in a city. \\
Distance profile & $\gamma_c(s)$ & The fraction of links whose scaled separation $s$ (distance between the two cells divided by the city scale) falls in a given bin, divided by the fraction of all cell pairs whose scaled separation falls in that bin. \\
Common profile & --- & The median of the distance profiles of all cities. \\
Controls & --- & Unlinked pairs of cells in the same city that are matched to a linked pair based on similarity in separation and other characteristics. \\
Excess & $\delta$ & The mean difference between linked pairs and their controls, in functional similarity or in coherence. The excess is summarized across countries by the median $\widehat\delta$ to ensure equal weighting. \\
Coherence & $z_{ij}$ & The Fisher-transformed correlation of the four city-relative annual changes in the development of two cells after the origin year $\tau$. \\
Distance-matched\newline baseline & --- & The Jaccard index between the networks of two time windows that is expected when the links of each window are placed at random among the pairs at the same separation. \\
Persistent link & --- & A link that is present again in the time window 4 years later (other links are called transient). \\
\bottomrule
\end{tabular}}
\end{table*}

The inferred coactivation networks across cities are sparse, with the median network containing roughly 0.6\% of all possible links (Appendix~\ref{supp:spatial}). Additionally, nearly all inferred links are the result of two cells brightening during the same months, rather than in different months (Appendix~\ref{supp:selection}). To describe the structure of each network, we define the degree of a cell as its number of links, a group as a connected component of the network, and reach as the fraction of a city's cells in its largest group. Reach distinguishes the two cities of Fig.~\ref{fig:framework}(a), and from 2022 to 2025 the median reach is 0.19, indicating that the largest group of a typical city contains roughly 1/5 of its cells (Supplementary Fig.~\ref{fig:states}). We also find that 450 of the 7,078 networks are empty (no set of links shortens the description length), and empty networks are most common in the brightest cities. In such cases, a bright and uniform core results in few residuals that are large enough to count as activations (Supplementary Fig.~\ref{fig:states}(b)).

\subsection{Joint development of linked locations}
\label{sec:results-external}
\begin{figure*}[tbp]
\centering
\includegraphics{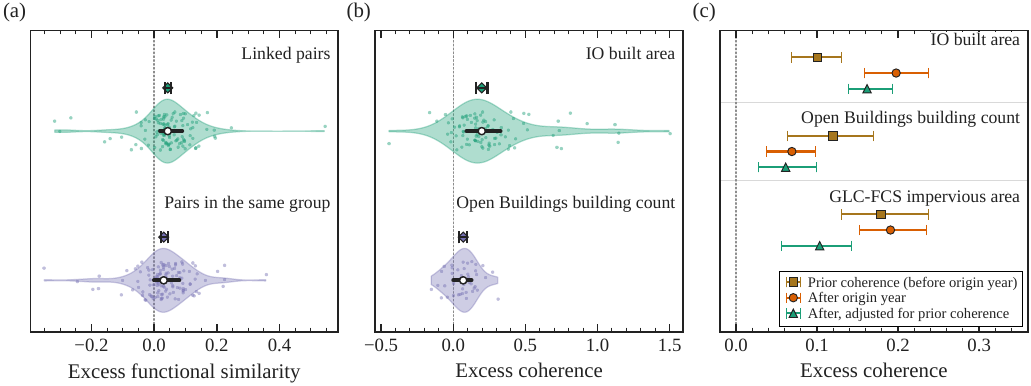}
\caption{\textbf{Functional similarity and later development of linked locations.} (a) Excess functional similarity (Eq.~\ref{eq:functional}) of linked pairs over matched unlinked pairs, by country, from 2022 to 2025 (118 countries). The excess is shown for linked pairs and for all pairs of locations within the same group. Each linked pair is compared with unlinked pairs matched based on separation, brightness and amenity count. (b) Excess coherence of development (Eq.~\ref{eq:coherence}) over the four annual changes after the origin year, in built area from IO (93 countries) and in building count from Open Buildings (44 countries). Controls are unlinked pairs matched on location characteristics and development over the 4 years before the origin year (Methods). (c) Excess coherence in each of the three datasets after the origin year (circles) and after adjustment for prior coherence (Eq.~\ref{eq:adjust}, triangles), together with the excess prior coherence before the origin year (squares), which is measured in impervious surface from GLC-FCS for all three comparisons. Violins show the distribution of the excess across countries, with white points giving medians and dark bars giving interquartile ranges, while diamonds give medians across countries (Eq.~\ref{eq:country}) and the bars on all medians give 95\% confidence intervals from a bootstrap over countries.}
\label{fig:validation}
\end{figure*}

We first test whether linked locations serve more similar urban functions than matched unlinked locations (Fig.~\ref{fig:validation}(a)). We summarize the urban function of each location by the fractions of its OpenStreetMap (OSM) features~\cite{haklay2008openstreetmap} that are commercial, industrial, residential and transit amenities, and we define the functional similarity of two locations as the cosine similarity of these fractions (Eq.~\ref{eq:cosine}). Each linked pair of cells is then compared with up to five unlinked pairs in the same city that are similar in separation, brightness and amenity count, which we call the controls of the linked pair. These controls are drawn at random from pairs in the same eighths of separation, mean radiance and mean amenity count as the linked pair. In the window 2022 to 2025, the functional similarity of linked pairs exceeds the similarity of their controls by $0.043\pm0.010$ across 118 countries ($\pm$ gives the half-width of the 95\% confidence interval, CI), and this excess is positive in 86\% of these countries. Pairs of locations in the same group (the same connected component of the network) show a smaller excess of $0.030$, whether linked directly or only through other locations (Appendix~\ref{supp:functional}).

We next test whether linked locations also develop together in the years after their network's corresponding time window. We define an origin year $\tau$ as a year that separates the time window of a network from the years in which later development is measured. For each network whose window ends before $\tau$, the development of a location is measured by its annual changes in built area, building count, or impervious area from $\tau$ to $\tau+4$, each relative to the city mean. We define the coherence $z_{ij}$ of locations $i$ and $j$ as the correlation of their four annual changes, using a Fisher transformation so that correlations can be directly averaged (Eqs.~\ref{eq:trajectory} and \ref{eq:fisher}). A high coherence $z_{ij}$ indicates that two locations $i$ and $j$ grow, stall, or decline relative to their city in the same years of the time period of interest. Each linked pair in the network is compared with unlinked pairs that are matched on location characteristics and on the development of each location over the 4 years before $\tau$ (Methods). We find for built area from the Impact Observatory (IO) dataset~\cite{impactobservatory2024lulc} that the coherence of linked pairs exceeds the coherence of their controls by $0.198\pm0.039$ across 93 countries, while for building counts from Google Open Buildings 2.5D Temporal (Open Buildings)~\cite{sirko2023sentinel2} the excess is smaller but also positive ($0.069\pm0.030$ across 44 countries), and in impervious surface from GLC-FCS30D (GLC-FCS)~\cite{zhang2024glcfcs30d} (for which the controls are matched only on location characteristics) the excess is 0.191 across 89 countries.

One possible concern with this comparison is that linked pairs may already have been developing together before the origin time $\tau$. Indeed, in GLC-FCS impervious surface, the coherence of linked pairs already exceeds the coherence of their controls before $\tau$ (Fig.~\ref{fig:validation}(c)), so we perform our analyses removing the part of the later coherence predicted by the prior coherence (Eq.~\ref{eq:adjust}). The remaining excesses are 0.162 for IO, 0.061 for Open Buildings and 0.103 for GLC-FCS (Appendix~\ref{supp:physical}), and in IO and Open Buildings (the two datasets that are independent of nighttime light), the adjustment removes less than 1/5 of the excess. For Open Buildings, the excess before the origin (measured from GLC-FCS) is larger than the excess after the origin, which indicates that the networks identify development already under way in this dataset. Overall, after the adjustment for prior coherence, a network constructed from 4 years of activations anticipates which pairs of places develop together over the following 4 years, most clearly in built area from IO. (In a similar way, co-occurrence has also been used to anticipate later change in the product space of national exports~\cite{hidalgo2007product}.) Finally, to test whether seasonal artifacts produce these associations, we reconstruct the networks without the three calendar months in which the residuals vary the most, finding that the associations of links with urban function and with later development in built area from IO remain positive (Appendix~\ref{supp:seasonal}).

\subsection{Universality in coactivation networks across cities}
\label{sec:results-universality}
\begin{figure*}[tbp]
\centering
\includegraphics[width=0.85\textwidth]{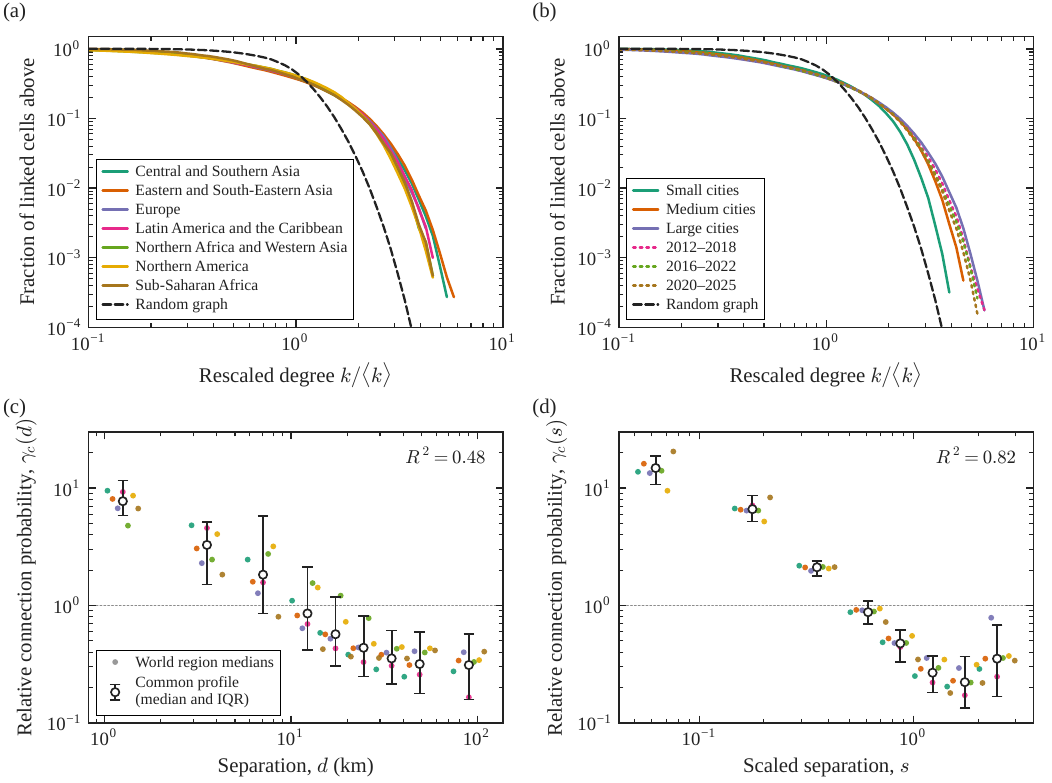}
\caption{\textbf{Collapse of the degree distributions and distance profiles of coactivation networks.} (a) Distribution of the rescaled degree $k/\langle k\rangle$ (Eq.~\ref{eq:rescaled-degree}), the degree of a linked cell divided by the mean degree of the linked cells in its network. Each curve gives the fraction of linked cells above a given value in one of seven world regions, while the dashed line gives the distribution expected for Erd\H{o}s-R\'enyi random graphs with the same mean degree as each network. Curves are drawn only where at least 20 cells lie above the threshold, and the world region of Australia and New Zealand, which has six cities, is not shown. (b) The same curves for cities divided into thirds of cell count (small, medium and large) and for networks divided into three periods, with each period labeled by the years it covers. (c) Relative connection probability $\gamma_c(d)$ (Eq.~\ref{eq:enrichment}) of a pair of cells versus their separation $d$ in kilometers. Colored points give the median distance profile of the cities in each world region (colored as in (a)), while open circles give the common profile (Eq.~\ref{eq:common}, the median across all 593 cities), and bars give the interquartile range. The dotted line marks the value of 1 expected if links did not depend at all on separation. (d) The same distance profiles $\gamma_c(s)$ against the scaled separation $s$ (Eq.~\ref{eq:scaled}), i.e., with separation divided by the city scale (the median separation of all pairs of cells in the city). The last bin, which contains all separations beyond 3 city scales, is not shown for clearer visualization. The value of $R^2$ (Eq.~\ref{eq:r2}) in (c) and (d) is the fraction of variance in the logarithms of the city distance profiles that is explained by the common profile.}
\label{fig:universality}
\end{figure*}

We next test whether the coactivation networks of different cities have any shared characteristics, given that cities differ widely in the number and length of their links. To compare cities, we define the rescaled degree of a linked cell as its degree divided by the mean degree of the linked cells in the same network. We observe that the distributions of the rescaled degree in different world regions collapse onto a nearly universal form (Fig.~\ref{fig:universality}(a)), with the Kolmogorov-Smirnov distance (the largest gap between two cumulative distributions) at most 0.08 between any two world regions and below 0.10 across all thirds of cell count and across periods (Fig.~\ref{fig:universality}(b)). The degree distribution is also much broader than in an Erd\H{o}s-R\'enyi random graph with the same mean degree (dashed line in Fig.~\ref{fig:universality}(a)).

We next examine how the probability of a link depends on the separation of the two cells. We define the city scale as the median separation of all pairs of cells in a city, and the distance profile of a city as the relative connection probability at each separation (i.e., the fraction of links at a given separation divided by the fraction of all cell pairs at that separation (Eq.~\ref{eq:enrichment})). When separation is measured in kilometers, the median of the city distance profiles (which we call the common profile) explains 48\% of the variance in the distance profiles of 593 cities (Fig.~\ref{fig:universality}(c)), and when separation is divided by the city scale, the common profile explains 82\% of the variance (Fig.~\ref{fig:universality}(d)). The common profile itself shows that cells that are close together are linked far more often than the density of the network predicts, and that this excess disappears at separations of around 1/2 of the city scale. We also find that the distance profiles exhibit approximate power-law decay beyond roughly 1.5 times the median spacing of neighboring cells, with a median exponent of 1.60 across cities (Supplementary Fig.~\ref{fig:distance}). Each doubling of distance therefore reduces the relative connection probability to roughly 1/3 of its value, with steeper decay in Sub-Saharan Africa than in Europe and Northern America after adjustment for brightness, cell count, physical extent and grid resolution (Appendix~\ref{supp:distance}). Despite these differences among world regions, however, the common profile explains most of the variation among the distance profiles of cities (Fig.~\ref{fig:universality}(d)).

\subsection{Recurrence of coactivation links across independent time windows}
\label{sec:results-temporal}
\begin{figure*}[tbp]
\centering
\includegraphics[width=0.9\textwidth]{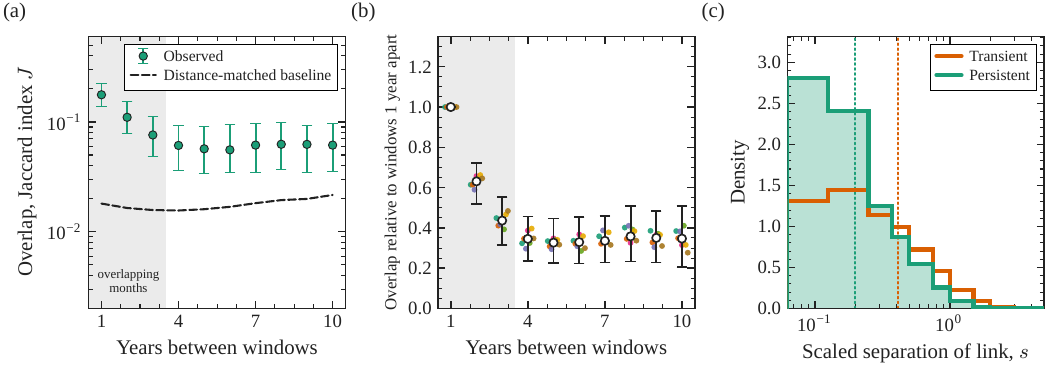}
\caption{\textbf{Recurrence and turnover of links across independent time windows.} (a) Overlap of the link sets of two time windows for the same city, measured by the Jaccard index $J$ (Eq.~\ref{eq:jaccard}), as a function of the number of years between the time windows. Points give medians and bars give interquartile ranges across cities, while the shaded region marks gaps at which the two windows have overlapping months. The dashed line gives the median of the distance-matched baseline $J_0$ (Eq.~\ref{eq:baseline}), which keeps the number of links of each window at each separation and places the links at random among the pairs at that separation (Methods). (b) The Jaccard index of (a) divided by its value for windows 1 year apart. Colored points give the medians of world regions, colored as in Fig.~\ref{fig:universality}(a), and open circles with bars give the median and interquartile range across all cities. (c) Distribution of the scaled separation $s$ (Eq.~\ref{eq:scaled}) of links over 495 cities, for both persistent links (present again 4 years later) and for transient links. Vertical lines mark the median across cities for the median scaled separation of the links in each city (0.20 for persistent links and 0.41 for transient links).}
\label{fig:persistence}
\end{figure*}

We next test whether the links of a city recur over time. To do so, we measure the overlap of the link sets of two windows with the Jaccard index, the number of links in both windows divided by the number of links in either window. Since windows 4 or more years apart have no overlapping months in our construction, the networks corresponding to two such windows are constructed from independent data. We find that for gaps of 4 to 10 years between the windows, the median Jaccard index is 0.06 and does not decrease with the gap (Fig.~\ref{fig:persistence}(a)). However, because nearby pairs are linked more often in every window, some overlap is expected from distance alone. We therefore compare the observed overlap with a distance-matched baseline that keeps the number of links of each window at each separation and places the links at random among the pairs at that separation, giving a Jaccard index of 0.017. This comparison shows that links recur roughly three times more often than expected based on their distance. Additionally, the observed overlap exceeds the baseline in nearly every city and at every gap between the windows. In every world region, the Jaccard index falls until the windows no longer have overlapping months (a gap of 4 years) and then remains constant, at roughly 1/3 of its value for windows 1 year apart (Fig.~\ref{fig:persistence}(b)). At the level of individual links, a median of 14\% of the links in a window are present again 4 years later, and we call such links persistent and the other links transient.

We find that persistent links are roughly half as long as transient links, with a median length of 0.20 city scales in the median city compared with 0.41 for transient links, while in nearly every city persistent links have a higher RMI than transient links (see Fig.~\ref{fig:persistence}(c)). We also find that although shorter links recur more often, recurrence relative to the distance-matched baseline is particularly strong among links spanning distances comparable to or greater than the city scale (Appendix~\ref{supp:universality}). Since local spillovers fade well within these distance ranges~\cite{rossihansberg2010,ahlfeldt2015}, the recurrence of long links shows that places depend on one another through channels other than proximity. A similar excess of long links has been found in climate networks constructed from synchronous extreme events~\cite{boers2019complex}.

\section{Discussion}
\label{sec:discussion}
We have shown that monthly nighttime light alone is enough to identify which places of a city develop together, revealing a form of urban organization that neither static measures of development nor the growth dynamics of individual locations can capture. We find that locations linked within coactivation networks of nighttime lights serve more similar urban functions than comparable unlinked locations and that the development of the linked locations is more coherent over the following 4 years. Coactivation networks therefore provide a leading indicator of joint development among urban areas. We also find that the degree distributions of the coactivation networks for 650 cities worldwide collapse onto a nearly universal form, and the probability of a link decays along a common profile when separation is divided by the city scale. Finally, we have shown that links recur in windows with no overlapping months substantially more often than expected based on their distance, despite most of these links turning over. These results show that nighttime light, which has been used to map where urban activity occurs, can also reveal how development is internally coordinated within cities worldwide.

A link between two places can indicate an interaction between the places or a joint response of both places to a common driver~\cite{liebhold2004spatial}. In our coactivation network framework, because the citywide component is removed before links are selected, such common drivers cannot be shocks that affect the whole city and must instead affect only some of the places in a city. Examples of these local drivers include developers or plans that commit to several places at once~\cite{henderson2009coordination}, the opening of transport lines, and changes in electricity supply that follow distribution zones. Besides interactions and common drivers, coordinated changes in nighttime light can also be produced by observational artifacts, such as festival lighting on movable dates and shared observation conditions (cloud cover or residual snow), similar to the head motion that has been found to produce spurious functional connectivity in brain imaging~\cite{power2012spurious}. Here we find that the associations of links with urban function and later development remain positive when the networks are reconstructed without the three calendar months in which the residuals vary the most (Appendix~\ref{supp:seasonal}). Distinguishing interactions between places from common drivers, however, requires additional data, and future work could combine coactivation networks with dated data on urban investment, employment, and electricity supply for this purpose.

Beyond the interpretation of individual links, the nearly universal degree distributions and the common profile we identify here place nighttime light coactivation among the properties of cities that follow common regularities worldwide, such as the scaling of urban outputs with population and the decay of visits with distance~\cite{bettencourt2007,schlapfer2021}. Since this decay of human trips and visits is also strong with distance~\cite{gonzalez2008,schlapfer2021}, future work could compare it with the decay of coactivation within the same city to test whether coordinated change extends beyond the range of daily trips.

Beyond these regularities, coactivation networks have several applications. First, infrastructure agencies must choose which growth areas to service together~\cite{infrastructurensw2022strategy}, and coactivation networks indicate early which areas develop together, including in cities where no planning data exist. More broadly, the turnover we find for links over time can be used as a record of how coordination changes, which future studies could relate to events such as transport openings or economic shocks. Second, because places that develop together are also hit by shocks together, coactivation may indicate exposure to shared risk. In ecology, for example, populations that fluctuate in synchrony have been found to face a higher risk of declining together~\cite{earn2000coherence}, because no population is left to buffer the others~\cite{liebhold2004spatial}. A similar effect has been found in housing markets, where returns that move together across metropolitan areas limit the benefit of spreading investment among them~\cite{cotter2015housing}. Future work could therefore test whether cities with higher reach in coactivation are more exposed to shared shocks, and whether the cells that resynchronize after a disaster correspond to a city's recovery~\cite{roman2019puertorico}. Third, coactivation networks can improve the evaluation of place-based policies, which compare treated areas with untreated areas and are biased by spillovers into nearby controls~\cite{hanson2013spillover}. Coactivation links can reduce this bias by identifying controls that are not linked to treated areas.

These applications are most relevant where the data used so far to measure the interdependence of places within a city (such as commuting, mobility, or employment data~\cite{burger2012,green2007functional,roth2011}) are missing, which is the case for most cities outside wealthy countries~\cite{bryan2020cities}. Nighttime light, in contrast, is available for nearly every city worldwide, but within cities it has mostly been used to locate urban centers from peaks in radiance~\cite{ma2020polycentric,marull2023nightlight}. Coactivation networks extend the use of nighttime light to identifying which places change together over time, including in the cities of developing countries that are expected to experience most urban growth this century~\cite{seto2012global}. Coactivation networks can therefore support monitoring programs such as Sustainable Development Goal 11, which require indicators that are comparable across countries. The existing indicator of urban expansion in this goal, Indicator 11.3.1, compares the rate at which a city consumes land with the rate at which its population grows, but it does not show whether the districts of the city develop together. Moreover, most of the data required for the goal do not exist for African cities~\cite{croese2021sdg11}, a gap that coactivation networks also help fill. The delimitation of functional areas faces the same lack of data, as functional areas are defined from human movement or communication~\cite{ratti2010redrawing}. Future work could therefore also divide coactivation networks into contiguous regions~\cite{kirkley2022regionalization,morelbalbi2024bayesian} and compare these regions with regions derived from mobility data in cities where both exist. The agreement between these two sets of regions could then indicate whether or not satellite data alone can delimit functional areas when alternative spatial interaction data is not available.

\section{Methods}
\label{sec:methods}

\subsection{Study areas and radiance processing}
\label{sec:framework-residual}For radiance data, we use the monthly radiance composite of VNP46A3 that excludes observations with snow cover and pools all viewing angles~\cite{nasa_blackmarble_guide2024}. The product flags each monthly value as good quality (a composite of more than three nightly observations), poor quality (three or fewer observations), or filled in from earlier years. We keep the values with either of the first two flags and exclude filled and missing values. We then aggregate radiance from the pixels of the product to hexagonal H3 grid cells, with cells at the edge of a study area clipped to the study area's polygon. The radiance of a cell is computed as the average of the pixels that it overlaps, with each pixel weighted by the area of its overlap with the cell. These areas are computed in an equal-area projection (EPSG 6933), so that the weights do not depend on latitude.

In each time window we retain the cells that are observed in at least 85\% of months, and gaps of up to 2 consecutive months are filled by linear interpolation without extrapolating endpoints while cells with longer gaps are excluded. A network is constructed for a study area with at least eight complete cells, and the H3 resolution of each study area is chosen once and held fixed across all time windows. To choose the resolution, we compute three scores for each of three candidate resolutions (H3 resolutions 6, 7, and 8, with cell areas of roughly 36, 5.2, and 0.7~km$^2$): (1) the fraction of cell months observed; (2) how weakly the radiance series of each cell is correlated with the series of the larger cell that contains it; and (3) how closely the number of usable cell months matches the number of ordered cell pairs. The H3 resolution level with the largest product of the three scores is selected such that each resolution is identified in a manner that is independent of the network and the downstream results.

Each of the 653 study areas is a GADM administrative polygon~\cite{gadm2022} that is matched to a catalog entry by location, country, name, and administrative level. Because the appropriate administrative level differs among countries, a polygon does not always cover the whole city of its catalog entry. (The study area of the New York entry, for example, is New York County (69.0~km$^2$), which is only the Manhattan borough of New York City.) The study areas therefore range from a single borough to large administrative units, and all comparisons among cities are comparisons of these polygons. Additionally, the boundaries are fixed over time, so comparisons between time windows refer to the same area. The aggregated radiance $y_{ci}(t)$ of cell $i$ in city $c$ in month $t$ is computed with these preprocessing steps for every city, cell, and month.

Because two places can be equally bright without developing together, and development appears as a change in brightness, we work with changes in aggregated radiance rather than with its raw values. Since the raw radiance values span several orders of magnitude between rural edges and city centers, before taking changes we transform the radiance as $\log[1+y_{ci}(t)]$. (This transformation also allows a change of the same relative size to count equally for both dim and bright cells.) Not all changes in radiance reflect development, however, since several external factors link nearly all cells of a city. One factor is the seasonal cycle, which brightens and dims every cell in the same calendar months through vegetation, snow, and holiday lighting. Other external factors are changes that affect the whole city at once, such as power outages, citywide economic shocks, and variations in sensor calibration. We therefore remove both sources of variation before pairs are tested, and set a threshold for the remaining changes, by transforming the radiance of each cell as
\begin{equation}
\begin{aligned}
\psi_{ci}(t) &= \Delta \log [1+y_{ci}(t)],\\
u_{ci}(t) &= \psi_{ci}(t)-\bar\psi_{ci,m(t)},\\
r_{ci}(t) &= u_{ci}(t)-\widetilde u_c(t),\\
\sigma_c &= \sqrt{\frac{1}{N_cT'}\sum_{i,t}\bigl[r_{ci}(t)-\bar r_c\bigr]^2},
\end{aligned}
\label{eq:residual}
\end{equation}
where $\Delta$ is the difference from the previous month and $m(t)$ is the calendar month associated with month $t$. The seasonal mean $\bar\psi_{ci,m}$ is the average of $\psi_{ci}$ over the 3 or 4 months of the time window that fall in calendar month $m$, which removes seasonality. The citywide component $\widetilde u_c(t)$, meanwhile, is the median of $u_{ci}(t)$ over all cells at time $t$. We use the median here rather than the mean so that a few cells with very large changes do not skew this citywide baseline, and therefore the remaining residual $r_{ci}(t)$ measures how much cell $i$ deviates from the rest of its city in month $t$. With the median, at most half of the cells have a positive residual in any month, so activations can arise only from changes that are specific to a minority of cells. A similar separation of common factors from dependence between particular units has been used in two-stage analyses of house prices, which remove common factors and then test pairs of regions~\cite{bailey2016twostage,holly2011spatial}. Finally, the activation threshold $\sigma_c$ is the standard deviation of the residuals $r_{ci}(t)$ of city $c$ in the time window, where $N_c$ is the number of cells of the city, $T'$ is the number of monthly changes in the window, and $\bar r_c$ is the mean of the residuals. (A floor of $10^{-9}$ keeps this threshold positive in the degenerate case of a city with no variation.)

The above transformations correspond to de-meaning for fixed effects at each cell and calendar month, as well as for each month of the time window, such that the residual isolates the change specific to one cell in one month. Together with the activation threshold, these leave the activations exactly unchanged under any transformation $\psi_{ci}(t)\to\kappa_c\psi_{ci}(t)+\theta_c(t)+\phi_{ci,m(t)}$ with $\kappa_c>0$, i.e., under any seasonal cycle $\phi_{ci,m}$ for a given cell, any citywide change $\theta_c(t)$, and any rescaling $\kappa_c$ of citywide fluctuations. The preprocessing therefore does not fix any quantity in units of radiance, and the seasonal means, the citywide median, and $\sigma_c$ are all computed from the city itself.

We can then define cell $i$ as active in month $t$ when its residual exceeds the activation threshold,
\begin{equation}
a_{ci}(t)=\mathbf 1\left[r_{ci}(t)>\sigma_c\right],
\label{eq:activation}
\end{equation}
where $\mathbf 1[\cdot]$ is the indicator function, equal to 1 when its condition holds and 0 when it does not. Because the threshold equals the standard deviation of the residuals within the city, a month is counted as an activation only when the brightening of a cell is large compared with the typical month-month variation in its city. We count only brightening as an activation, and not dimming, since brightening marks new activity such as construction, the lighting of new buildings, or electrification, and dimming is ambiguous because it also occurs due to more efficient lighting replacements such as LED lighting~\cite{kyba2017}, which lowers the measured radiance without any decline in activity. We also use the same threshold for all cells of a city instead of a separate threshold for each cell, since a separate threshold constructed through the variation of an individual series would make every cell active in roughly the same number of months, such that a cell whose radiance barely changes would produce just as many activations as a cell under rapid development. With a common threshold, a cell is active more often when its changes are larger in magnitude, and this difference among cells is part of what the coactivation networks aim to measure. Finally, the adjustment for calendar month removes the mean seasonal change of each cell, but the residuals can still vary more in some calendar months than in others. We test whether this remaining seasonal variation produces our results by reconstructing the networks without the calendar months in which the residuals vary the most (Appendix~\ref{supp:seasonal}).

It is worth noting that these preprocessing steps define the events from which the networks are inferred, and they are separate from the inference of the networks itself. Given the binary activation histories, the number and location of links are selected without any tunable parameter (see below), so no choice in the preprocessing directly sets the density of a network or the strength that a link must have. The preprocessing is also identical in every city and time window, and the activation threshold is computed from the data of each city rather than fixed in units of radiance, such that networks remain comparable across cities with very different brightness.

Additionally, other definitions of an event are possible within the same framework, for example a different multiple of the standard deviation or a different treatment of the seasonal cycle, and each would give a network indicating the corresponding type of coordinated change. The threshold of one standard deviation used here is aimed at targeting coincident brightening events rather than weak correlation among all changes. This multiple of $\sigma_c$ is the one conventional choice in the construction, and it is dimensionless. (For Gaussian residuals a cell exceeds $\sigma_c$ in 16\% of months, a fraction similar to the fraction of time points used to define coactivation in brain imaging~\cite{liu2013timevarying}, whereas it exceeds $2\sigma_c$ in roughly 1/47 months, which is too few for coincidences between two cells to be distinguished from chance.) For our comparisons with urban function and with later development, we use datasets here that do not play any role in the preprocessing.

\subsection{Network construction}
\label{sec:framework-mdl}Given the binary activation histories, we construct the coactivation network of each city in two steps. We first score every pair of cells by how much information is shared by their activation histories, and we then select the set of pairs whose shared information is sufficient for justifying their description using a coactivation link. Both steps are formulated in terms of description length, i.e., the amount of information needed to transmit the activation data to a receiver, such that the score of a pair and the cost of a link are measured in the same units (nats) and can be compared directly. (Throughout, we use natural logarithms so that description lengths are in units of nats.)

We score each pair of cells with the reduced mutual information (RMI)~\cite{newman2020improved}, since while the standard (Shannon) mutual information measures the information that two sequences share, it is biased upward for short sequences such that two completely unrelated cells share information by chance alone. (The RMI correction is substantial here because each time window contains only $T'=47$ monthly changes, corresponding to a time window of 48 months.) RMI removes the bias of the Shannon mutual information by accounting for the information needed to describe the joint statistics of the activation sequences for the two cells. To define RMI, we denote by $n^{ij}_{ab}$ the number of months in which cell $i$ is in state $a$ and cell $j$ is in state $b$, where state 1 indicates active and state 0 indicates inactive. The marginal sums $n^{ij}_{a\cdot}=\sum_b n^{ij}_{ab}$ and $n^{ij}_{\cdot b}=\sum_a n^{ij}_{ab}$ are then the numbers of months that cell $i$ spends in state $a$ and that cell $j$ spends in state $b$, respectively. We also use $\mathcal M(K,T')=\binom{K+T'-1}{T'}$ to count the number of ways to distribute $T'$ observations among $K$ states.

RMI compares two ways of transmitting the activation histories of a pair of cells. In the first, each history is transmitted separately. To transmit one binary sequence, we first send the numbers of months in each state (one of $\mathcal M(2,T')$ possibilities) and then the sequence itself (one of $T'!/(n^{ij}_{0\cdot}!\,n^{ij}_{1\cdot}!)$ arrangements with these counts). Transmitting the two sequences separately therefore costs us
\begin{equation*}
2\log\mathcal M(2,T')+\log\frac{T'!}{\prod_a n^{ij}_{a\cdot}!}+\log\frac{T'!}{\prod_b n^{ij}_{\cdot b}!}
\end{equation*}
nats of information. We then consider a second method of transmission, where the two histories are transmitted jointly by sending the four counts $n^{ij}_{ab}$ (one of $\mathcal M(4,T')$ possibilities) and then the joint sequence (one of $T'!/\prod_{a,b}n^{ij}_{ab}!$ arrangements). This joint information transmission is shorter when the two cells tend to be active in the same months, because the joint sequence is then more predictable than the two separate sequences individually. We define the RMI as the cost of the first (separate) transmission minus the cost of the second (joint) transmission,
\begin{equation}
\begin{aligned}
\RMI_{cij}={}&2\log\mathcal M(2,T')-\log\mathcal M(4,T')\\
&+\log(T'!)-\sum_a\log(n^{ij}_{a\cdot}!)\\
&-\sum_b\log(n^{ij}_{\cdot b}!)+\sum_{a,b}\log(n^{ij}_{ab}!),
\end{aligned}
\label{eq:rmi}
\end{equation}
which is the number of nats saved by describing the two cells together. The first two terms of Eq.~\ref{eq:rmi} are the correction for short sequences, as they subtract the additional cost of sending four joint counts in place of the two counts of each cell. (This score differs slightly from the original reduced mutual information~\cite{newman2020improved}, since the joint counts are sent with a uniform prior and the number of sequences is counted exactly rather than approximated.) The RMI is positive when the activation histories of the cells are more efficiently encoded together, and it is negative when they are more efficiently encoded separately.

A positive RMI alone does not justify a link, however, because a city with $N_c$ cells has $\Omega_c=\binom{N_c}{2}$ pairs, and among thousands of pairs some will have positive RMI by chance. We therefore select the links with a minimum description length (MDL) criterion for network reconstruction~\cite{malizia2026reconstructability,peixoto2025mdl}, which treats the network as part of the description of the data. Under this criterion, a link is worth including only if it shortens the total description of the activation histories, and this total has two parts. The first part is the cost of specifying the network itself, which is $\log\binom{\Omega_c}{E}$ nats for a network with $E$ links, as this is the information needed to specify which $E$ of the $\Omega_c$ pairs are linked. The second part is the saving from including the links to transmit the activation series, as each link allows its two cells to be described jointly and therefore reduces the description length by the RMI of the pair. For a given number of links $E$, the shortest description is obtained with the $E$ pairs of highest RMI, so we order the pairs by RMI and choose the number of links that minimizes the description length
\begin{equation}
\begin{aligned}
\cL_c(E)={}&
\log\binom{\Omega_c}{E}
-\sum_{e=1}^{E}\RMI_{c(e)},\\
E_c^*={}&
\argmin_{0\le E\le \lfloor\Omega_c/2\rfloor}
\cL_c(E),
\end{aligned}
\label{eq:code}
\end{equation}
where $\RMI_{c(e)}$ is the $e$th largest RMI among the pairs of city $c$. In this minimization, the $E$th link shortens the description length only when its RMI exceeds $\log[(\Omega_c-E+1)/E]$, the additional cost of specifying one more pair. For example, in Nagpur (Fig.~\ref{fig:framework}(d)), which has 15,576 cell pairs, this additional cost is 4.3 nats at the selected number of 201 links. We evaluate $\cL_c(E)$ for every value of $E$ up to half of the pairs, since the cost of specifying the network is symmetric and falls again beyond this point, where it would favor dense networks for reasons unrelated to the data. The empty network has a description length of $\cL_c(0)=0$ and is selected when no set of links gives a shorter description length. Thus, our method returns an empty network for a city when the observations do not support any links under the MDL criterion.

Our MDL criterion for inference has three consequences for how the coactivation networks should be interpreted. First, the number of links is not chosen by the analyst. Instead, the sparsity of each network follows from the balance between the information that cell pairs share and the cost of specifying the links, so the selection of links is entirely free of tunable parameters. Second, the criterion acts as a correction for the number of pairs tested. Apart from its first two terms, Eq.~\ref{eq:rmi} equals $-\log P^{\rm hyp}_{cij}$, where $P^{\rm hyp}_{cij}$ is the probability of the observed table of joint activation counts under the hypergeometric distribution of Fisher's exact test, so that $\RMI_{cij}=-\log P^{\rm hyp}_{cij}$ up to a small constant for specifying the activation counts. (This constant is given by $-\log[(T'+2)(T'+3)/(6(T'+1))]=-2.14$ for this case and depends only on the length of the time window, so the same regularization condition applies to every city and time window.) Equation~\ref{eq:code} therefore includes the $E$th link for our particular dataset only if its pair has $P^{\rm hyp}_{cij}<e^{-2.14}E/(\Omega_c-E+1)$, which is a condition that becomes stricter when a city has more pairs and when fewer links are selected. Unlike a significance test, however, this condition requires no significance level to be chosen. Third, because the MDL criterion adds the compression associated with each cell pair separately, cells that respond to the same external driver will form densely linked sets even when the cells do not depend on one another directly. A link therefore indicates statistical dependence between two cells, which is not necessarily a direct interaction. (For the same reason, an external influence that impacts $m$ cells can give each of them up to $m-1$ links, such that the degree of a cell can reflect its shared external drivers with other cells rather than separate interactions.)

We also test whether simpler constructions give the same networks, and find that they do not. Scanning over thresholds for Pearson correlation, we find that the MDL network selection criterion is not reproduced by any single threshold, as the threshold that matches the MDL link count differs among networks (median of 0.79 and interquartile range of $[0.74,0.85]$ across non-empty networks). Moreover, with the correlation threshold set at the median of these matching thresholds, the networks selected by Pearson correlation vary substantially in density relative to the networks selected by MDL, with the ratio of the two densities having an interquartile range $[0.53,2.48]$. The RMI correction for short sequences is also necessary, as without this correction the same MDL criterion places a median of 91\% of cells in the largest group for each network (Appendix~\ref{supp:selection}).

Finally, to summarize the extent of each inferred coactivation network, we define the reach
\begin{equation}
\lambda_c=\frac{|C_1|}{N_c},
\label{eq:reach}
\end{equation}
where $C_1$ is the largest group (connected component) of the network, with $\lambda_c=0$ for empty networks (Supplementary Fig.~\ref{fig:states}(a)). Reach therefore gives the fraction of cells that are connected to one another through chains of links.

\subsection{Rescaled degree distributions}
\label{sec:methods-universality}Networks of different cities have different numbers of links due to their different sizes, so their degree distributions cannot be compared directly. To compare the shape of these distributions, we define the rescaled degree of a linked cell as
\begin{equation}
k_{\text{rescaled}} = \frac{k}{\langle k\rangle},
\label{eq:rescaled-degree}
\end{equation}
its degree $k$ divided by the mean degree $\langle k\rangle$ of the linked cells in the same network. (We consider only linked cells because most cells of a sparse network have no links.) We pool the rescaled degrees over networks with at least 20 links, as smaller networks do not have a large enough sample to form a meaningful distribution, and compare two sets of networks by the two-sample Kolmogorov-Smirnov distance, the largest gap between their cumulative distributions. As a reference for what the distribution would look like without any heterogeneity among cells, we give each network the degree distribution of an Erd\H{o}s-R\'enyi random graph with the same mean degree over linked cells. In this reference, the degree of a linked cell follows a Poisson distribution conditioned on at least one link, since unlinked cells are not counted. The reference degrees are rescaled in the same way as the observed degrees, and each network is weighted by its number of linked cells.

\subsection{Distance profiles and decay models}
\label{sec:methods-distance}We define the separation $d_{ij}$ of cells $i$ and $j$ as the planar distance between their centers. To measure how the probability of a link depends on the distance between two cells, we require a measure of distance that can be compared across cities as well as a measure of link probability that does not depend on the shape of a city. We therefore measure separation relative to the size of each city using the city scale $\widetilde d_c$, which we define as the median of $d_{ij}$ over all cell pairs in city $c$, and the scaled separation $s_{ij}$,
\begin{equation}
\widetilde d_c=\median_{i<j}\,d_{ij},\qquad s_{ij}=\frac{d_{ij}}{\widetilde d_c}.
\label{eq:scaled}
\end{equation}
 Since the number of cell pairs available at each separation differs among cities, as it depends on the size and shape of the study area, we define the relative connection probability at scaled separation $s$ as
\begin{equation}
\gamma_c(s)=\frac{E_c(s)\,/\,E_c^*}{\Omega_c(s)\,/\,\Omega_c},
\label{eq:enrichment}
\end{equation}
where $E_c(s)$ and $\Omega_c(s)$ are the numbers of links and cell pairs of city $c$ whose scaled separation falls in the bin that contains $s$, and $E_c^*$ and $\Omega_c$ are the total numbers of links and of cell pairs. A value $\gamma_c(s)=1$ indicates that links at this separation are as common as predicted by the density of the network, while values $\gamma_c(s)>1$ indicate an excess of links at the corresponding cell separation. Computing $\gamma_c(s)$ for every bin gives the distance profile of a city, which describes how the probability of a link changes with the separation of two cells. To test whether scaling by city size matters, we also compute the distance profile with raw separation $d_{ij}$ measured in kilometers in place of scaled separation $s_{ij}$, which we write as $\gamma_c(d)$. In both cases, a profile is first computed with nine bins of separation for each network with at least 40 cells and 20 links, ensuring that each bin contains enough pairs. Since each city has up to 11 networks from overlapping time windows, we take the median of these profiles across windows as the distance profile for the city. Each world region is then summarized by the median and interquartile range of the distance profiles of its cities to give an aggregate measure for the region in Fig.~\ref{fig:universality}.

To test whether the distance profiles of different cities follow a common form, we define the common profile as the median of the distance profiles of all cities in each bin,
\begin{equation}
\widetilde\gamma(s)=\median_{c}\,\gamma_c(s).
\label{eq:common}
\end{equation}
To measure how well the common profile describes individual cities, we define $R^2$ as the fraction of the variance in the logarithms of the distance profiles of cities that the common profile explains, i.e.,
\begin{equation}
R^2=1-\frac{\sum_{c,s}[\log\gamma_c(s)-\log\widetilde\gamma(s)]^2}{\sum_{c,s}[\log\gamma_c(s)-\mu]^2},
\label{eq:r2}
\end{equation}
where the sums run over cities and bins and $\mu$ is the mean of $\log\gamma_c(s)$ over all cities and bins. We use logarithms because the distance profiles span more than an order of magnitude between short and long separations, and bins with fewer than 10 cell pairs or with no links are left out, so the number of cities that contribute varies by bin. To identify which unit of distance gives the best collapse, we repeat this comparison with separation in kilometers and with scaled separation.

To describe the form of the decay, we fit two models of $p(d)$, the probability that a cell pair at separation $d$ is linked,
\begin{equation}
\begin{gathered}
p(d)\propto d^{-\alpha}\quad\text{(power law)},\\
p(d)\propto e^{-\eta d}\quad\text{(exponential)}.
\end{gathered}
\label{eq:decay}
\end{equation}
The power law model has no characteristic length, whereas the exponential model decays over a fixed length, so comparing the two models tests whether coactivation has a typical range. (These models are the fitted counterpart of the distance profile, as $\gamma_c(s)$ equals the fraction of cell pairs in the bin at $s$ that are linked, divided by the density of the network, whereas $p(d)$ is a model of this fraction as a function of distance.) We fit both models only beyond the neighbor cutoff, i.e., for pairs with $d_{ij}>1.5\widetilde h_c$, where $\widetilde h_c$ is the median spacing between neighboring cells. This cutoff is imposed to exclude adjacent cells, whose radiance can be correlated through satellite pixels that overlap both cells. The parameters of each decay fit maximize the Bernoulli likelihood of the presence or absence of a link over all cell pairs beyond the cutoff, after which we compare the two models by how well they predict pairs that were not used in the fit. For this model comparison, the cells of each city are split into five folds, and each model is fit on four folds and scored by the log likelihood of the pairs in the fifth fold. We split cells rather than pairs in this analysis because pairs that share a cell are not independent.

Finally, because world regions differ in the brightness, size, and grid resolution of their cities, we estimate the differences in the fitted exponent among world regions using a least squares regression of the exponent on world region indicators, with brightness, cell count, physical extent, and grid resolution as covariates (Appendix~\ref{supp:distance}).

\subsection{Link recurrence}
\label{sec:methods-recurrence}To measure the recurrence of links over time, we define the overlap of two time windows of a city as the Jaccard index of their link sets,
\begin{equation}
J=\frac{E_{12}}{E_1+E_2-E_{12}},
\label{eq:jaccard}
\end{equation}
where $E_{12}$ is the number of links in both windows and $E_1$ and $E_2$ are the numbers of links in each window, so that the denominator is the number of links in either window. Because a cell is included in a network only if it meets the observation requirements for that time window (see above), the sets of cells can differ between two time windows for the same city. The Jaccard index is therefore computed on the cells common to both time windows, and both windows need at least 20 links on these common cells to be considered. We consider windows that are 4 or more years apart, as these windows have no overlapping months and their networks are therefore constructed from independent data.

However, some overlap between two such networks is expected even if no individual link recurred for reasons other than distance, because nearby pairs are linked more often in every window. To account for this effect, we construct a distance-matched baseline, in which each window retains its number of links at each cell separation but the links are placed at random among the pairs at that separation. Specifically, the cell pairs among the common cells are divided into 24 bins of separation, each with the same number of cell pairs. Letting $\Omega_b$ be the number of pairs in bin $b$, and $E_{1b}$ and $E_{2b}$ the numbers of links of the first and second window in bin $b$, under random placement a pair in bin $b$ is linked in both windows with probability $(E_{1b}/\Omega_b)(E_{2b}/\Omega_b)$, which gives the expected overlap $O$ and the baseline Jaccard index $J_0$,
\begin{equation}
O=\sum_b\frac{E_{1b}E_{2b}}{\Omega_b},\qquad J_0=\frac{O}{E_1+E_2-O}.
\label{eq:baseline}
\end{equation}
Since each city has 11 windows, it has several pairs of windows with the same gap (e.g., seven pairs of windows with a gap of 4 years between their start dates). For each city, for both the observed Jaccard index and the baseline we first take the median over all pairs of windows with the same gap. We then take the median of these values over the gaps of 4 to 10 years, which gives one observed and one baseline Jaccard index for the city. Finally, by taking the ratio of the observed Jaccard index of a city to its baseline, we can measure how much more often the coactivation links for that city recur than expected based on their distance.

We also follow individual links over time. We call a link persistent when the same pair of cells is linked in the time window 4 years later for the same city, and transient when the pair is no longer linked 4 years later. To compute the fraction of persistent links of a city, we pool the links from all its windows as these links turn over. To test whether link recurrence depends on the length of a link, we compare the number of links of one window that are present again 4 to 10 years later with the number expected if each link recurred with the baseline probability $E_{2b}/\Omega_b$ corresponding to its separation bin.

\subsection{External comparisons}
\label{sec:results-robust}We test whether links reflect genuine relations between places by comparing linked pairs of cells with unlinked pairs using two data sources unrelated to the coactivation network construction procedure, namely the urban function of the cells and their later physical development.

To compare linked locations by urban function, we describe each cell $i$ by $\bm f_i=(f_{i1},\ldots,f_{i4})$, the fractions of commercial, industrial, residential, and transit amenities among its OSM features. The transit class contains stations and public transport facilities, the industrial class contains factories and warehouses, the commercial class contains retail, offices, and services, and the residential class contains housing and associated land uses. (A feature that belongs to several classes at once is assigned to the first of these classes in the order transit, industrial, commercial, and residential.) We define the functional similarity of cells $i$ and $j$ as the cosine similarity of these fractions,
\begin{equation}
\operatorname{sim}(i,j)=\frac{\bm f_i\cdot\bm f_j}{\|\bm f_i\|_2\,\|\bm f_j\|_2},
\label{eq:cosine}
\end{equation}
which compares the composition of amenities in two cells regardless of how many amenities each cell has.

Linked pairs may be functionally similar for reasons unrelated to coactivation, as nearby cells tend to have similar functions, and brightness as well as the number of amenities both vary with function. We therefore compare each linked pair with unlinked pairs of the same city that are similar in these respects~\cite{stuart2010matching,austin2009balance}. To find these similar unlinked cell pairs for matching, we sort the cell pairs of a city into bins according to three variables: (1) the separation of the two cells, (2) their mean radiance, and (3) their mean amenity count. Each variable is divided into eight ranges that contain equal numbers of pairs, so that two pairs in the same bin are similar in all three variables. For each linked pair in the coactivation network, we then draw up to five unlinked pairs at random from the same bin as its controls. Since the OSM snapshot dates from 2026 and the completeness of OSM data varies widely among places~\cite{herfort2023osmcomplete}, matching on amenity count also ensures that each linked pair is compared with unlinked pairs that are mapped to a similar level of detail (Appendix~\ref{supp:functional}).

We then define the excess functional similarity of city $c$ as the mean difference in similarity between each linked pair and its controls,
\begin{equation}
\delta_{c}=\frac{\sum_{x\in\mathcal P_{c}}\sum_{x'\in\mathcal K_x}\bigl[\operatorname{sim}(x)-\operatorname{sim}(x')\bigr]}{\sum_{x\in\mathcal P_{c}}|\mathcal K_x|},
\label{eq:functional}
\end{equation}
where $\mathcal P_{c}$ is the set of linked pairs in city $c$ with valid controls, $\mathcal K_x$ is the set of controls of pair $x$, and $\operatorname{sim}(x)$ denotes the functional similarity of the two cells that form pair $x$. To test whether this similarity extends to cells that are connected only through other cells, we repeat the comparison for all pairs of cells in the same group (i.e., the same connected component of the network).

We next test whether locations that are linked before an origin year $\tau$ follow more similar trajectories of physical development after $\tau$. For this test, we use three datasets that measure different aspects of physical development in every year. The Impact Observatory (IO) dataset~\cite{impactobservatory2024lulc} gives the built area of each location from annual land cover maps for 2017 to 2023, and the Google Open Buildings 2.5D Temporal (Open Buildings) dataset~\cite{sirko2023sentinel2} gives the number of buildings in each location for 2016 to 2023. Both datasets are derived from daytime satellite imagery and are therefore independent of nighttime light. The third dataset, GLC-FCS30D (GLC-FCS)~\cite{zhang2024glcfcs30d}, gives the impervious area of each location, i.e., the area covered by surfaces such as roads, roofs, and pavement. We treat GLC-FCS as a secondary comparison, because its impervious layer is partly derived from earlier impervious surface datasets~\cite{zhang2022gisd30}, one of which used nighttime light~\cite{zhang2020impervious}. Each dataset is aggregated to the same H3 cells as the radiance, and the origin years are chosen so that 4 years of development are available after each origin year $\tau$ (Appendix~\ref{supp:physical}).

From each dataset, we describe the development of a location after $\tau$ by a trajectory of four annual changes. As for radiance, we measure these changes on a logarithmic scale, so that growth of the same relative size counts equally in sparsely and densely built locations. We also measure the changes relative to the rest of the city, so that growth shared by the whole city does not make all pairs appear coherent. For an annual outcome $o_i(t)$ of location $i$ (built area, building count, or impervious area in year $t$), we write $\ell_i(t)=\log[1+\max\{o_i(t),0\}]$, and define the trajectory of location $i$ as
\begin{align}
g_i(t)&=\Delta\ell_i(t)-\overline{\Delta\ell}_c(t),\\
\bm g_i&=\bigl(g_i(\tau+1),\ldots,g_i(\tau+4)\bigr),
\label{eq:trajectory}
\end{align}
where $\Delta\ell_i(t)$ is the change from year $t-1$ to year $t$ and $\overline{\Delta\ell}_c(t)$ is the mean of this change over the eligible cells of city $c$. A positive value of $g_i(t)$ therefore indicates that location $i$ grew faster than its city in year $t$, and a negative value indicates that it grew more slowly.

To measure whether two locations develop together, we define the coherence of locations $i$ and $j$ as the Pearson correlation $\rho$ of their trajectories after a Fisher transformation,
\begin{equation}
z_{ij}=\operatorname{artanh}\rho(\bm g_i,\bm g_j),
\label{eq:fisher}
\end{equation}
which stretches correlations near $\pm1$ so that differences between correlations can be averaged. (For two independent trajectories, $z_{ij}$ has mean 0 and standard deviation $\pi/\sqrt{12}\approx0.91$ since the Pearson correlation of two independent Gaussian trajectories of four changes is uniform on $[-1,1]$ with $z_{ij}$ following a logistic distribution.) A high coherence indicates that during the years when one location grows faster than the rest of its city, the other location also grows faster than the rest of the city, irrespective of the total growth of either location.

As for urban function, linked pairs may develop coherently for reasons unrelated to coactivation, such as their distance or the fact that both locations were already growing. We therefore compare each coactivation link with controls that are matched based on these properties. The controls of a link $\{i,j\}$ are constructed by keeping one of its cells $i$ fixed and replacing the other cell $j$ with similar unlinked cells $j'$. A cell $j'$ is a candidate as a similar cell as $j$ when $j'$ is not linked to $i$ and the distances $d_{ij'}$ and $d_{ij}$ differ by at most 1/10 of the city scale, so that the control pair has nearly the same separation as the original link. Candidates are then ranked by how closely their covariates match the covariates of $j$ (the standardized distance in covariate space) plus their mismatch in distance, and the five closest candidates are kept. The covariates used for comparison are the distance from the city center, cell area, development level in the origin year, radiance dynamics, seasonality, and observational coverage, each standardized by subtracting its city median and dividing by its city interquartile range. For IO and Open Buildings, we add three covariates that describe the development of each location over the 4 years before $\tau$ (its stock, growth trend, and volatility of change), so that a control $j'$ has a similar history of development as the cell $j$ it replaces. We then repeat the process while fixing $j$, and average the results.

To check that this matching succeeds, we compare the history covariates of each replaced cell with those of its controls. For each covariate, we compute the difference between the mean of the replaced cells and the mean of their controls, divided by the standard deviation of the covariate within the city~\cite{austin2009balance}. For the IO dataset, this standardized difference is below 0.14 in absolute value for all three history covariates, indicating that the controls are very similar to the cells they replace in terms of their prior development, such that the matching is balanced (Appendix~\ref{supp:physical}). For city $c$ and origin year $\tau$, we then define the excess coherence as
\begin{equation}
\delta_{c\tau}=\frac{1}{|\mathcal E_{c\tau}|}\sum_{\{i,j\}\in\mathcal E_{c\tau}}[z_{ij}-\overline z^{\,\mathrm{match}}_{ij}],
\label{eq:coherence}
\end{equation}
where $\mathcal E_{c\tau}$ is the set of links with valid controls and outcomes and $\overline z^{\,\mathrm{match}}_{ij}$ is the mean coherence of the controls of link $\{i,j\}$ (Eq.~\ref{eq:fisher}).

The history covariates describe each location separately, so the matching does not account for whether two locations were already developing together before $\tau$. To test whether the networks anticipate joint development beyond such prior coherence, we compute the prior coherence $z^-_{ij}$ from GLC-FCS impervious area over $\tau-5$ to $\tau-1$, in the same way as in Eq.~\ref{eq:fisher}. Within each matched set $q$, which contains one linked pair $\{i,j\}$ and its control pairs $\{i,j'\}$, we write $z^-_{qx}$ for the prior coherence of pair $x$ and $\bar z^{\,-}_q$ for the mean prior coherence in the set. We then remove the part of the later coherence $z^+_{qx}$ (the coherence of Eq.~\ref{eq:fisher}) that is predicted by the prior coherence,
\begin{equation}
z^{\mathrm{adj}}_{qx}=z^+_{qx}-\widehat\beta\,\bigl(z^-_{qx}-\bar z^{\,-}_q\bigr),
\label{eq:adjust}
\end{equation}
where $\widehat\beta$ is the slope of a least squares regression of $z^+$ on the centered $z^-$ across all matched pairs (Eq.~\ref{eq:supp-beta}). Finally, the excess coherence of linked pairs over their controls is recomputed with the adjusted values (see Appendix~\ref{supp:physical} for the matching details and eligibility rules).

Finally, because countries contribute very different numbers of cities, we give every country equal weight by summarizing each excess as a median over cities, then over windows or origin years, then over countries,
\begin{equation}
\widehat\delta=\median_{\nu,\tau,c\in\mathcal C_{\nu}}\big\{\delta_{c\tau}\big\},
\label{eq:country}
\end{equation}
where $\mathcal C_\nu$ is the set of cities in country $\nu$ (for functional similarity, $\tau$ indexes the time window and $\delta_{c\tau}$ is the excess $\delta_c$ of Eq.~\ref{eq:functional} in that window). Since the cities within a country are not independent, we compute confidence intervals with a bootstrap over countries~\cite{efron1979bootstrap}, in which countries are resampled with replacement and all cities of a sampled country are kept together.

\subsection{Seasonal test}
\label{sec:methods-tests}Artifacts such as festival lighting, snow, and cloud cover occur in particular calendar months, and could appear as residuals that vary unusually strongly across cells in those months. To test whether such artifacts produce the coactivation links, we rank the calendar months of each time window by how much the residuals vary across cells and years. The network for this window is then reconstructed without the three calendar months in which the residuals vary most, and the external comparisons described above are repeated on the reconstructed networks. Removing months also shortens the activation histories, which by itself reduces the number of links. As a control for this effect, we also reconstruct the network without three calendar months chosen at random (Appendix~\ref{supp:seasonal}).

\section{Data availability}
\label{sec:data-availability}
All data used in this study are openly available from their providers, and the cities are taken from a published global catalog of urban nighttime light~\cite{pei2025hdntl}. Monthly radiance from NASA Black Marble VNP46A3 Collection~2 is distributed through the NASA Level-1 and Atmosphere Archive and Distribution System Distributed Active Archive Center (LAADS DAAC)~\cite{nasa_vnp46a3_002}. Administrative boundaries are from version 4.1 of the GADM database~\cite{gadm2022}, and amenities are from OpenStreetMap~\cite{haklay2008openstreetmap}, which is available under the Open Database License~\cite{osm_copyright}. Annual land cover is from Impact Observatory~\cite{impactobservatory2024lulc}, building counts are from Google Open Buildings 2.5D Temporal~\cite{sirko2023sentinel2}, and the history of impervious surface is from GLC-FCS30D~\cite{zhang2024glcfcs30d}. The coactivation networks of all cities and windows are available at \url{https://github.com/baiyueh/NTL-coactivation}, and the monthly radiance of the H3 cells from which they are built is available at \url{https://doi.org/10.5281/zenodo.24735570}.

\section{Code availability}
\label{sec:code-availability}
The analysis code is available at \url{https://github.com/baiyueh/NTL-coactivation}.

\section{Author contributions}
\label{sec:contributions}
\noindent B.H.: Conceptualization, Methodology, Formal Analysis, Data Curation, Software, Visualization, Writing – Original Draft, Writing – Review \& Editing.\\

\noindent A.K.: Conceptualization, Methodology, Writing – Original Draft, Writing – Review \& Editing, Supervision.

\section{Competing interests}
\label{sec:competing}
The authors declare no competing interests.

\clearpage
\onecolumngrid
\section*{Appendices}
\setcounter{suppsection}{0}
\setcounter{equation}{0}
\renewcommand{\theequation}{S\arabic{equation}}
\renewcommand{\theHequation}{S\arabic{equation}}
\setcounter{table}{0}
\renewcommand{\thetable}{S\arabic{table}}
\renewcommand{\theHtable}{S\arabic{table}}
\setcounter{figure}{0}
\renewcommand{\thefigure}{S\arabic{figure}}
\renewcommand{\theHfigure}{S\arabic{figure}}

\suppsection{Study areas and networks}{supp:spatial}

With the selected resolutions, aggregating radiance by exact pixel overlap yields 127,345 H3 cells across the 653 study areas. We group the study areas into eight world regions adapted from the United Nations Sustainable Development Goals groupings~\cite{un_sdg_regions}, in which Europe and Northern America are treated separately and Oceania is represented by Australia and New Zealand. (Because Australia and New Zealand contribute only six cities, this world region is left out of comparisons among world regions.) The 653 study areas and 11 time windows give 7,183 possible networks, and networks can be constructed for 7,078 of these in 650 cities using the construction criteria. The three remaining cities (Helsinki, Oslo, and Saint Petersburg) have fewer than eight complete cells in every window, and of the 650 cities, 627 have a network in all 11 windows. The median city has 159 cells, and the median density (fraction of cell pairs that are linked) in each window lies between 0.0036 and 0.0106. In total, the networks contain 1,906,822 selected links, and 450 networks are empty. (A network is counted as empty, rather than missing entirely from the dataset, when observations are sufficient but no link is selected by the MDL procedure.)

\begin{figure*}[!ht]
\centering
\includegraphics{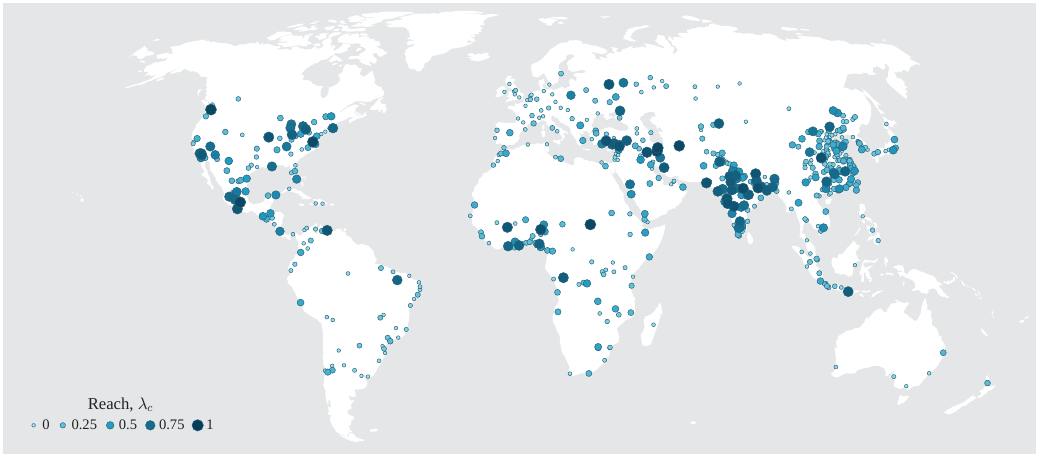}
\caption{\textbf{Geographic coverage of the study areas.} The 648 study areas with a network in the window 2022 to 2025. Larger, darker blue points indicate greater network reach (Eq.~\ref{eq:reach}), with empty networks having a reach of 0.}
\label{fig:supp-geography}
\end{figure*}

\suppsection{Pairwise scores, link selection, and alternative selection rules}{supp:selection}

\suppsub{Sign of association and extent of the networks}{supp:score}

\begin{figure*}[!ht]
\centering
\includegraphics[width=0.8\textwidth]{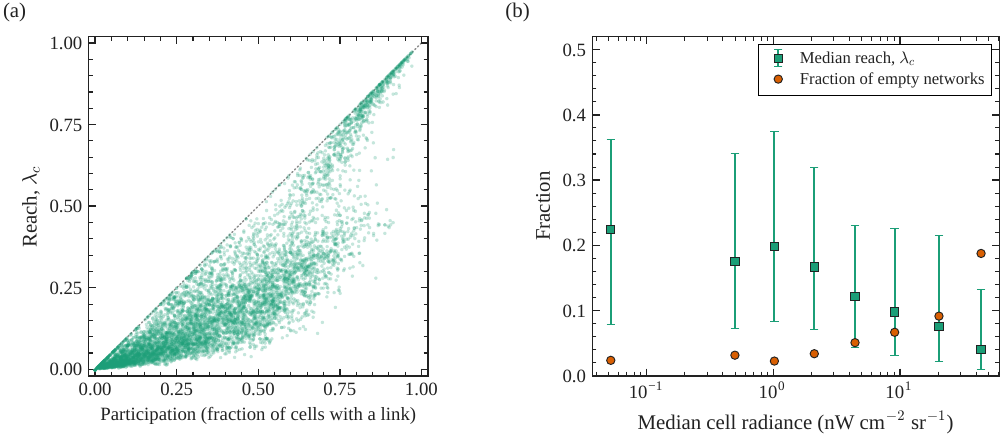}
\caption{\textbf{Participation and reach of coactivation networks.} (a) Participation (the fraction of cells with at least one link) and reach (Eq.~\ref{eq:reach}) for all 7,078 networks. Each point is a network, and the dotted line marks equal participation and reach. The 450 empty networks lie at the origin. (b) Median reach and the fraction of empty networks across eight equal bins of median cell radiance in the city, with all networks pooled. Bars give the interquartile range of reach within each bin.}
\label{fig:states}
\end{figure*}

RMI measures the strength of the association between two cells but does not fix its sign, so we check the sign for every selected link. Of the 1,906,822 selected links, 1,906,469 (99.98\%) connect cells that are active together more often than independence predicts, i.e., $T'n_{11}^{ij}>n_{1\cdot}^{ij}n_{\cdot1}^{ij}$. To describe the extent of the resulting networks, Supplementary Fig.~\ref{fig:states} shows participation (the fraction of cells with at least one link) and reach for every network, as well as how reach and the fraction of empty networks change with city brightness.

\suppsub{Alternative selection rules}{supp:alternatives}

We next test how the small-sample correction in RMI affects the networks. To isolate the effect of the correction, we first draw 160 of the 648 cities with a network in the window 2022 to 2025 at random and keep the 139 cities with at least 40 cells observed in all 48 months of that window (only these cells are used). We then keep the activation histories fixed for this sample, and in these cities we replace RMI with the uncorrected mutual information,
\begin{equation}
\operatorname{MI}_{ij}
=
T'\sum_{a,b}\widehat p_{ab}
\log\frac{\widehat p_{ab}}
{\widehat p_{a\cdot}\widehat p_{\cdot b}},
\qquad
\widehat p_{ab}=\frac{n_{ab}^{ij}}{T'},
\end{equation}
and keep the selection rule of Eq.~\ref{eq:code}. Median reach rises from 0.159 under RMI with MDL selection to 0.912 under the uncorrected mutual information, which indicates that the correction is needed to obtain sparse networks.

\suppsection{Recurrence of links}{supp:universality}

Pairs of windows 4 to 10 years apart with at least 20 links each on their common cells occur in 546 cities. Across these cities, the median Jaccard index is 0.063 and the median of the distance-matched baseline is 0.017, with a median ratio of the index to the baseline of 3.2 (interquartile range $[2.2,5.4]$) and the index exceeding the baseline in 98\% of cities. This ratio falls from 3.6 at a gap of 4 years to 2.6 at a gap of 10 years (the baseline rises from 0.016 to 0.022 while the observed index stays near 0.06). Relative to windows 1 year apart, the median Jaccard index lies between 0.33 and 0.36 at every gap from 4 to 10 years. At the level of individual links, persistent links are shorter than transient links in 98\% of the 495 cities with persistent links, and have a higher median RMI in 92\% of these cities.

To measure how recurrence depends on the length of a link, we consider each pair of time windows that are 4 to 10 years apart. We sort the links of the earlier window into bins according to their length (measured in units of the city scale), and for each bin we compute the fraction of these links that are present again in the later window. We define the expected recurrence of a link as the baseline probability $E_{2b}/\Omega_b$ of its separation bin $b$ in the later window, and pool all pairs of windows 4 to 10 years apart. The fraction of links that recur falls from 0.31 for links shorter than 1/8 of the city scale to roughly 0.05 beyond 1.5 city scales. Relative to the baseline, however, links shorter than 1/2 of the city scale recur more often than expected by a factor of 2.1 to 2.8, while links between 0.75 and 2 city scales recur more often than expected by a factor of 4.6 to 5.4, and longer links by a factor of 3.7.

\suppsection{Matching of linked and unlinked pairs}{supp:functional}

The bins described in Methods divide separation, pair mean radiance, and pair mean amenity count into eight ranges with equal numbers of pairs, each computed over all cell pairs of the city. Within its bin, the controls of a linked pair are drawn without replacement, although a control may be used for several linked pairs. We omit linked pairs without valid controls from the comparison, and confidence intervals use 2,000 bootstrap draws in which all cities and periods of a sampled country are kept together. With this matching, all pairs in the same group show an excess functional similarity of 0.030 (95\% CI 0.021 to 0.043) in the window 2022 to 2025.

\suppsection{Distance decay models}{supp:distance}

\suppsub{Relative connection probability}{supp:rcp}

The relative connection probability of Eq.~\ref{eq:enrichment} is computed with separation in units of the city scale (i.e., scaled separation) and with separation in kilometers. The profile is undefined for empty networks and for bins without cell pairs, while bins with cell pairs but no links take the value 0. We compute the profiles for networks with at least 40 cells and 20 links, which gives 4,989 networks across 593 cities. For these profiles, the scaled bin edges are $0,\tfrac18,\tfrac14,\tfrac12,\tfrac34,1,\tfrac32,2,3,\infty$, and the bin edges in kilometers are $0,2.5,5,10,15,20,30,40,60,\infty$. Each city is then represented by its median profile across eligible windows before world regions are summarized. The variance explained by the common profile is computed from log profiles, which leave out bins without links.

\suppsub{Fitted decay}{supp:fit}

The power law and exponential models of Methods (Eq.~\ref{eq:decay}) are fit separately in each network. The fits use the windows 2012 to 2015, 2016 to 2019, and 2022 to 2025, which have no overlapping months. Each network needs at least 20 links beyond the neighbor cutoff, which leaves 1,167 networks in 525 cities and 104 countries. We define $\widetilde\alpha_c$ as the median fitted exponent of city $c$ across its eligible windows. Across cities, the median exponent is 1.60 (95\% CI 1.52 to 1.72), where the confidence interval is from a bootstrap over countries, and the fitted range covers roughly one decade of distance.

\begin{figure*}[!ht]
\centering
\includegraphics[width=0.85\textwidth]{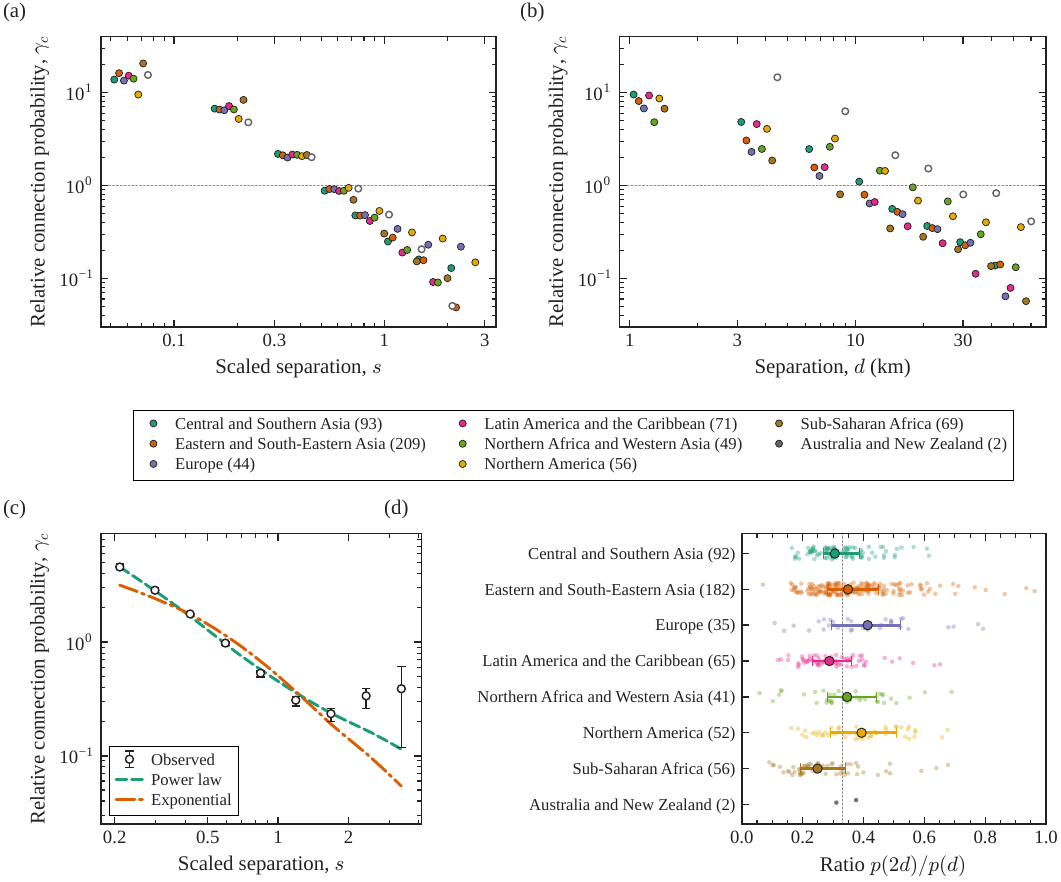}
\caption{\textbf{Decay of coactivation links with distance.} (a,b) Relative connection probability (Eq.~\ref{eq:enrichment}) against scaled separation $s$ (a) and separation $d$ in kilometers (b). Markers give the medians across the cities of each world region, and are offset sideways within each bin for legibility. Open markers indicate bins with data from fewer than five cities or from less than 1/5 of the cities in a world region. Australia and New Zealand, with only two eligible cities, are shown but left out of the comparisons among world regions. Profiles use 593 cities with at least 40 cells and 20 links, over 11 overlapping windows. Numbers in the legend give the number of cities in each world region. (c) Observed relative connection probability with power law and exponential fits (Eq.~\ref{eq:decay}, beyond 1.5 times the median spacing between neighboring cells). Error bars give 95\% confidence intervals from a bootstrap over countries. (d) Ratio of the connection probability at twice a distance to the connection probability at that distance, $p(2d)/p(d)=2^{-\alpha}$ (Eq.~\ref{eq:supp-distance-ratio}), under the fitted power law. Points give cities, circles give the medians of world regions, and bars give interquartile ranges. The dotted line marks the overall median of 0.33. Panels (c) and (d) use 1,167 networks from 525 cities in three windows with no overlapping months, each with at least 20 links beyond the neighbor cutoff.}
\label{fig:distance}
\end{figure*}

The fitted exponent determines how fast the connection probability decays. Under the power law, $p(2d)/p(d)=(2d)^{-\alpha}/d^{-\alpha}=2^{-\alpha}$ whenever both distances lie in the fitted range, and for city $c$ we define this ratio as
\begin{equation}
\xi_c=2^{-\widetilde\alpha_c}=\frac{p(2d)}{p(d)}.
\label{eq:supp-distance-ratio}
\end{equation}
Across cities, the median of $\xi_c$ is 0.331 (95\% CI 0.303 to 0.348), and the medians of world regions range from 0.25 in Sub-Saharan Africa to 0.41 in Europe (Supplementary Fig.~\ref{fig:distance}(d)). To test whether these differences among world regions remain after adjustment for city characteristics, we regress $\widetilde\alpha_c$ by ordinary least squares on world region indicators and four covariates, with standard errors clustered by country. The covariates are $\log(1+\text{median cell radiance})$, log cell count, the log city scale in kilometers as a measure of physical extent, and indicators of H3 resolution. Relative to Sub-Saharan Africa, the exponent is lower by 0.493 in Europe (95\% CI 0.125 to 0.861) and by 0.501 in Northern America (95\% CI 0.219 to 0.782).

\suppsub{Model comparison}{supp:sensitivity}

Finally, we compare the power law and the exponential fit by their prediction on withheld cells (Methods). The power law predicts better in 68.5\% of cities (95\% CI 63.9 to 71.7), with a median gain of 0.225 nats per 1,000 withheld pairs (95\% CI 0.172 to 0.280).

\suppsection{Physical outcomes, controls and inference}{supp:physical}

\suppsub{Outcomes and coherence}{supp:outcomes}

We use three datasets of physical development. Annual built area for 2017 to 2023 is from Impact Observatory (IO)~\cite{impactobservatory2024lulc}, building count for 2016 to 2023 is from Google Open Buildings 2.5D Temporal (Open Buildings)~\cite{sirko2023sentinel2}, and impervious area is from GLC-FCS30D (GLC-FCS)~\cite{zhang2024glcfcs30d}, which is used both for the outcome comparison and for the histories before each origin year. GLC-FCS is a secondary comparison because its impervious layer incorporates the GISD30 global impervious surface dataset~\cite{zhang2022gisd30}. (The training samples and mapped extents of GISD30 are partly derived from earlier impervious surface datasets, one of which was produced partly from nighttime light~\cite{zhang2020impervious}.)

To relate these datasets to the cells, IO and Open Buildings rasters are aggregated to H3 cells by exact overlap area, and each GLC-FCS pixel is assigned to the cell that contains its center. We define the valid fraction of a cell as the fraction of its area covered by valid pixels in a given year, and require a valid fraction of at least 0.80 for IO and GLC-FCS and at least 0.90 for Open Buildings. Open Buildings outcomes are divided by their valid fraction to adjust for coverage, and IO built area is capped at the clipped cell area. We also define a cell as eligible when all four of its annual changes are defined and are not all equal. Each combination of a city and an origin year needs at least 20 eligible cells and 10 links between eligible cells.

\suppsub{Matched controls}{supp:controls}

The matching described in Methods uses: (1) the outcome level in the origin year; (2) the mean, trend, volatility, and seasonality of radiance; (3) the observational coverage; (4) the distance from the city center; and (5) the clipped cell area. The coherence of the controls is then averaged for each fixed cell, over the two cells of each link then over the links of each city and origin year to give $\delta_{c\tau}$ in Eq.~\ref{eq:coherence}. The excesses are aggregated by Eq.~\ref{eq:country} over the origin years 2017 to 2019 for IO, 2016 to 2019 for Open Buildings, and 2016 to 2018 for GLC-FCS, and each country must contribute to every origin year of a dataset. Confidence intervals use 2,000 bootstrap draws in which the cities and origin years of a sampled country are kept together.

For IO and Open Buildings, the matching based on history adds three GLC-FCS measures of each cell over $\tau-4$ to $\tau-1$: (1) Stock gives the logarithm of 1 plus the capped impervious area, (2) trend gives the fitted linear slope of the stock, and (3) volatility gives the standard deviation of the annual changes in the stock. To check the balance of this matching, we compute absolute standardized mean differences between replaced cells and controls, scaled by the standard deviation within each city~\cite{austin2009balance}, which are at most 0.132 across covariates and IO origin years. In contrast, the secondary GLC-FCS comparison matches on the location covariates alone and applies the eligibility rules to matched pairs after the controls are chosen.

\suppsub{Prior coherence adjustment}{supp:prior}

The prior coherence $z^-$ applies the trajectory construction to GLC-FCS levels at $\tau-5$ to $\tau-1$. For these levels, stock is capped at the clipped cell area, valid fractions must be at least 0.80, and changes are centered within each city and year. No observation at or after $\tau$ enters $z^-$, and $z^-$ is computed from GLC-FCS for all three outcome datasets. For each outcome dataset, the slope within sets is given by
\begin{equation}
\label{eq:supp-beta}
\widehat\beta=
\frac{\sum_{q,x}(z_{qx}^{-}-\bar z_q^{-})(z_{qx}^{+}-\bar z_q^{+})}
{\sum_{q,x}(z_{qx}^{-}-\bar z_q^{-})^2},
\end{equation}
with $\bar z_q^{+}$ the mean later coherence and $\bar z_q^{-}$ the mean prior coherence over the pairs $x$ of matched set $q$. The slope is fitted once for each dataset and held fixed in the bootstrap. With this slope, the excesses of linked pairs over their controls are recomputed on the same matched sets and aggregated as above (Supplementary Table~\ref{tab:supp-coherence}).

\begin{table}[!ht]
\centering
\caption{Excess coherence of linked pairs over matched controls.}
\label{tab:supp-coherence}
\CompactTableSetup
\begin{tabular}{@{}lccc@{}}
\toprule
 & IO & Open Buildings & GLC-FCS \\
\midrule
Countries & 93 & 44 & 89 \\
Later coherence & $0.198$ [0.159, 0.237] & $0.069$ [0.038, 0.098] & $0.191$ [0.152, 0.235] \\
Later coherence, adjusted for prior coherence & $0.162$ [0.138, 0.193] & $0.061$ [0.028, 0.099] & $0.103$ [0.056, 0.142] \\
Prior coherence & $0.101$ [0.069, 0.130] & $0.120$ [0.064, 0.169] & $0.179$ [0.130, 0.237] \\
\bottomrule
\end{tabular}
\par\smallskip{\footnotesize Brackets give 95\% confidence intervals from a bootstrap over countries. GLC-FCS controls are matched without the history covariates.}
\end{table}

\suppsection{Networks with the most variable months omitted}{supp:seasonal}

Calendar months are ranked within each network by how much the residual changes vary across cells and years. The network is then reconstructed after excluding the three most variable calendar months, which leaves 35 to 36 monthly changes, while the seasonal means of the remaining months and the city medians for each month are unchanged. As a control, a random comparison removes three calendar months that are drawn once at random for each network. (January has one change fewer than the other months and is drawn only when it is among the three most variable months, so both versions remove the same number of changes.) In the 648 networks of the window 2022 to 2025, the median link count is 99.5, and falls to 11 after excluding the three most variable months and to 20 after excluding three random months. The number of nonempty networks in these variants is 516 and 543, respectively, compared with 616 for the original networks. Additionally, excluding the three most variable months reproduces 13.3\% of the original links, compared with 41.5\% for three random months.

Despite these changes in the networks, the associations of links with urban function and with later development remain. Because removing months leaves some cities with an empty network, we compare the reconstructed networks with the original networks using only the cities that have links with valid controls in both versions. In the reconstructed networks, the functional similarity of linked pairs exceeds the similarity of their controls by 0.061 (95\% CI 0.040 to 0.083) across 92 countries, and the later coherence of linked pairs exceeds the coherence of their controls by 0.161 (95\% CI 0.101 to 0.257) across 52 countries. The paired confidence intervals for the change in these excesses relative to the original networks include 0 under both exclusions.

\end{document}